\documentclass[runningheads]{llncs}
\usepackage[T1]{fontenc}
\usepackage[utf8]{inputenc}
\usepackage{amsmath,amssymb}
\usepackage{booktabs,array,tabularx}
\usepackage{microtype}
\usepackage{url}
\usepackage{hyperref}
\hypersetup{
  colorlinks=true,
  linkcolor=black,
  citecolor=black,
  urlcolor=black,
  pdfauthor={Ji-Yuan Lo, Chung-Chi Chen}
}
\newcommand{\ind}[1]{\mathbf{1}\{#1\}}

\newcommand{\BAtrans}{\mathrm{BA}_{\mathrm{trans}}}
\newcolumntype{Y}{>{\raggedright\arraybackslash}X}
\title{Beyond Asset Recurrence:\\Transition-Specific Evaluation for Signed Next-Basket Recommendation}
\titlerunning{Transition-Specific Evaluation for Signed Recommendation}
\author{Ji-Yuan Lo\inst{1} \and Chung-Chi Chen\inst{2}}
\authorrunning{J.-Y. Lo and C.-C. Chen}
\institute{National Taiwan University, Taipei, Taiwan \\
\email{b11703036@ntu.edu.tw} \and
National Institute of Informatics, Tokyo, Japan \\
\email{chen@nii.ac.jp}}

\begin{document}
\maketitle

\begin{abstract}
An item can recur while its associated action changes. Standard next-basket evaluation does not reveal whether a system retrieves such transitions or merely repeats predictable actions on familiar items. We study this distinction in signed financial recommendation, where both buying and selling are relevant targets. In a five-day broker-branch cohort, 99.70\% of targets are previously observed assets, yet 44.85\% of those targets switch their last recorded side. Switching remains common under stricter and sign-based target definitions, although below an entity-preserving null. Across ten systems, rankings by all-target and switch-target signed recall differ substantially (Kendall's $\tau=-.200$, entity-bootstrap 95\% CI $[-.333,-.111]$); three of the four strongest all-target systems fall below Random on switches. A retrieval--direction decomposition shows that their deficit arises chiefly after retrieving a switch asset, when assigning its side. We argue that signed recommendation should report all-target, continuation, and switch recall together with switch-asset retrieval and conditional direction accuracy.
\end{abstract}

\section{Introduction}
A recommender can identify every next-basket item and still assign most associated actions incorrectly. Suppose an entity previously bought assets $A$ and $B$ and sold $C$, then next sells $A$ and buys $B$ and $C$. Repeating the three assets obtains perfect asset retrieval, but repeating their last sides yields only one correct asset--action pair. Thus, \emph{item recurrence does not imply action continuation}.

Repeat-aware next-basket research distinguishes familiar items from new ones~\cite{hu2020frequency,li2023reality}, while multi-behavior recommendation represents interactions such as viewing, purchasing, or liking~\cite{jin2020mbgcn,liu2024mbgen}. These perspectives leave an evaluation question open: among recurring items, does the predicted action \emph{continue} or \emph{switch}? Aggregate accuracy can be dominated by continuations even when a system rarely covers switches. This matters whenever an action changes the meaning of an item hit. In finance, retrieving the correct asset with the wrong buy/sell side is not a signed hit; a change-sensitive downstream use may specifically require reversals. We do not assume switches are universally more valuable, but their coverage is a distinct capability that an aggregate score cannot identify.

We examine public broker-branch direction disclosures as a signed next-basket task. Our study asks two questions: whether switch prevalence and the continuation--switch gap survive alternative target definitions, and whether evaluating switches changes conclusions about complete ranking systems when the metric is held fixed. The resulting short paper makes two contributions. First, it gives a transition-specific protocol that separates asset retrieval from direction assignment and compares all, continuation, and switch targets under the same signed-recall definition. Second, across four target constructions and ten systems, it shows that recurrence is not continuation and that strong aggregate systems can fail specifically at assigning directions to retrieved switch assets. The output is a compact reporting tuple that can extend to other typed or reversible actions.

\section{Related Work}
Next-basket models capture sequential dependence through frequency-aware histories and attentive encoders~\cite{hu2020frequency,kang2018sasrec}. Repeat-aware evaluation further distinguishes repetition from exploration and shows that common experimental choices can alter conclusions~\cite{li2023reality}. We refine the repeated-item population by whether its current action agrees with the last observed action. This is distinct from recommending a new item or a previously unseen item--action pair.

Multi-behavior recommenders jointly model action types through behavior-aware graphs or generation~\cite{jin2020mbgcn,liu2024mbgen}. Our contribution is evaluative rather than architectural: once actions are encoded, we ask which transitions a ranking covers. This follows broader evidence that candidate construction, temporal leakage, and exposure assumptions shape offline recommendation results~\cite{ji2023leakage,schnabel2016treatments}. Financial recommendation also distinguishes transaction prediction from investment utility~\cite{sanz2024far,sanz2026investors}; we evaluate recorded behavior and make no profitability claim.

\section{Task and Evaluation}
\subsection{Data and temporal protocol}
We collect public Fubon e-broker DJ branch-flow pages for Taiwan-listed equities~\cite{fubon2026branches}. For each stock and trading day, they report up to fifteen branches with the largest net buying and fifteen with the largest net selling. The corpus contains 2,918,747 disclosures from January 2023 through June 2026. We select 40 branches and 345 assets using training-period information. Training ends on 30 June 2025, validation covers July--December 2025, and testing uses 2026. The test set has 847 branch--date queries over 22 decision dates and 96,349 target occurrences.

Daily disclosed amounts receive their reported signs, are divided by the stock's strictly preceding twenty-day average volume, and are summed over a five-trading-day window. For entity $u$ and decision time $t$, training-window 33rd and 67th percentiles define sell and buy targets; intermediate values are neutral. Opposing same-day disclosures are netted before labeling. This produces two baskets, $\mathcal B_q^-$ and $\mathcal B_q^+$, whose union is the target asset set $\mathcal U_q$. A ranker returns one list
\begin{equation}
L_q=((s_{qj},\hat d_{qj}))_{j=1}^{K},\qquad K=10,
\end{equation}
with at most one of the 345 assets in each position and $\hat d_{qj}\in\{-1,+1\}$. Both sides can be relevant; separate baskets do not double the output budget. Evaluation uses all 690 asset--direction choices and no sampled test negatives.

\subsection{Transition labels and measures}
For target asset $s$, let $D_q(s)$ be its current side and $D_q^-(s)$ its last usable side before the query. We label it \emph{new} if no prior side exists, \emph{continuation} if $D_q(s)=D_q^-(s)$, and \emph{switch} otherwise. Recent means that the last observation is no more than five trading days old. These are crossed annotations: recurrence concerns whether the asset is known, whereas transition concerns whether its action agrees with its prior side.

For a target population $S$, pooled asset and signed recall are
\begin{align}
R_{\mathrm{asset}}^S@K
 &=\frac{\sum_{q,j}\ind{s_{qj}\in\mathcal U_q^S}}
 {\sum_q|\mathcal U_q^S|},\\
R_{\mathrm{signed}}^S@K
 &=\frac{\sum_{q,j}\ind{s_{qj}\in\mathcal U_q^S,\ \hat d_{qj}=D_q(s_{qj})}}
 {\sum_q|\mathcal U_q^S|}.
\end{align}
Direction accuracy conditions on retrieved target assets. With the same population and cutoff, the counts give the exact diagnostic identity
\begin{equation}
R_{\mathrm{signed}}^S@K
=R_{\mathrm{asset}}^S@K\,
\mathrm{Acc}_{\mathrm{dir}\mid\mathrm{asset\ hit}}^S@K.
\label{eq:decomposition}
\end{equation}
We also report query-mean asset precision. The finite-$K$ all-target recall ceiling is .0879 because target baskets are dense. All-target and switch-target system ranks use the same pooled signed recall; only the evaluated target population changes.

\subsection{Systems and robustness controls}
The ten systems cover complementary signals. GBDT is a three-class gradient-boosted tree~\cite{friedman2001gbm} over causal flow features and a direction-blind TIFU-KNN candidate rank; TimeDecayCF exponentially discounts each branch's past asset interactions. TIFU-KNN~\cite{hu2020frequency} blends a decayed personal profile with nearest branches, while PrevBasket repeats the preceding basket and UserPopular ranks each branch's training counts. Signed SASRec~\cite{kang2018sasrec} uses buy/sell item tokens, and SessionKNN scores assets from the nearest past baskets~\cite{ludewig2018session}. TIGER-lite adapts TIGER~\cite{rajput2023tiger} by replacing its RQ-VAE with residual $k$-means over training-only co-trading profiles and using a compact decoder-only Transformer. MB-LightGCN is a deliberately compact adaptation of MBGCN~\cite{jin2020mbgcn} and LightGCN~\cite{he2020lightgcn}: it uses one shared user--signed-item graph, but omits MBGCN's behavior-strength and item--item propagation modules. Random completes the comparison. Asset-only scorers are fitted separately on buy and sell channels before merging their scores into 690 directional choices. Hyperparameters are selected on validation signed NDCG.

We refit target labels at 20/80 and 10/90 training quantiles and also use the sign of nonzero net flow. An entity-preserving null permutes prior sides within each entity 2,000 times, retaining marginal side frequencies while breaking their pairing with current targets. Rank uncertainty resamples entities and recomputes every system ordering; we report the percentile interval from 4,000 bootstrap samples~\cite{efron1993bootstrap}. Reproduction code and execution instructions are available at \url{https://anonymous.4open.science/r/Beyond-Asset-Recurrence/}.

\section{Results}
\subsection{Recurrence is not continuation}
Under the primary 33/67 definition, 99.70\% of targets have a usable prior side, but 44.85\% of those targets switch it. Here \emph{frozen GBDT} means that the model fitted under the primary training labels and its signed test ranking are held fixed while targets are redefined. Among recent targets, it obtains signed R@10 of .1069 on continuations and .0078 on switches. Switches also constitute only 25.21\% of its prior-known hits, compared with 44.85\% of targets, showing that selection favors continuations before direction is assessed.

Table~\ref{tab:targets} shows that this finding is not tied to one threshold. Switch prevalence remains 40.03--46.61\%, whereas all four 95\% null randomization intervals lie within [.4906, .5027]. This gap indicates modest persistence rather than random alternation. Crucially, the 10/90 definition reduces mean target size from 113.8 to 31.8 and Random P@10 from .3292 to .0890, yet the continuation--switch gap grows from .0991 to .1836. Thus, the result survives a substantially sparser target construction. Every buy and sell tail has the intended positive and negative sign, respectively.

\begin{table}[t]
\caption{Target-construction robustness on the fixed 847-query cohort. Prior is the known-target share; switch and null are rates within prior-known targets. C/S restrict both targets and denominators to recent (at most five-day) continuations/switches; Table~\ref{tab:systems} uses all such targets regardless of recency.}
\label{tab:targets}
\centering\small
\setlength{\tabcolsep}{2.5pt}
\begin{tabular}{@{}lrrrrrrr@{}}
\toprule
Target & Mean $|\mathcal U_q|$ & Prior & Switch & Null & C & S & Random P@10\\
\midrule
33/67 & 113.8 & .9970 & .4485 & .4994 & .1069 & .0078 & .3292\\
20/80 & 65.5  & .9975 & .4280 & .4985 & .1440 & .0107 & .1829\\
10/90 & 31.8  & .9976 & .4003 & .4967 & .1974 & .0138 & .0890\\
Sign  & 186.3 & .9957 & .4661 & .4993 & .0778 & .0054 & .5357\\
\bottomrule
\end{tabular}
\end{table}

\subsection{Changing the population changes the system ordering}
Table~\ref{tab:systems} holds signed recall fixed while moving from all targets to continuations or switches. All ten ranks change, and all-target versus switch-target ranks have Kendall's $\tau=-.200$ with entity-bootstrap 95\% CI $[-.333,-.111]$. The discrepancy therefore reflects the evaluated population rather than a comparison between NDCG and recall.

\begin{table}[t]
\caption{Transition-specific evaluation at $K=10$, ordered by all-target signed recall. Parentheses give all/switch rank. Switch direction accuracy conditions on asset hits.}
\label{tab:systems}
\centering\scriptsize
\setlength{\tabcolsep}{2.1pt}
\begin{tabularx}{\linewidth}{@{}Yrrrrr@{}}
\toprule
System & \shortstack{All signed\\R (rank)} & \shortstack{Continue\\signed R} & \shortstack{Switch\\asset R} & \shortstack{Switch signed\\R (rank)} & \shortstack{Switch-hit\\dir. acc.}\\
\midrule
GBDT        & .0529 (1)  & .0910 & .0390 & .0065 (10) & .1660\\
TimeDecayCF & .0472 (2)  & .0769 & .0455 & .0110 (8)  & .2425\\
TIFU-KNN    & .0430 (3)  & .0642 & .0444 & .0172 (5)  & .3871\\
PrevBasket  & .0424 (4)  & .0699 & .0474 & .0089 (9)  & .1877\\
SASRec      & .0328 (5)  & .0409 & .0464 & .0229 (1)  & .4942\\
UserPopular & .0270 (6)  & .0308 & .0472 & .0225 (2)  & .4776\\
TIGER-lite  & .0224 (7)  & .0246 & .0397 & .0199 (3)  & .5012\\
SessionKNN  & .0201 (8)  & .0227 & .0398 & .0171 (6)  & .4297\\
MB-LightGCN & .0175 (9)  & .0179 & .0333 & .0173 (4)  & .5192\\
Random      & .0147 (10) & .0144 & .0297 & .0149 (7)  & .5020\\
\bottomrule
\end{tabularx}
\end{table}

GBDT, TimeDecayCF, and PrevBasket rank first, second, and fourth overall but fall below Random on signed switch recall. Equation~\ref{eq:decomposition} locates the deficit chiefly in direction assignment: all three retrieve more switch assets than Random (.0390--.0474 versus .0297), yet assign the correct side to only .1660--.2425 of those hits. SASRec and UserPopular retrieve comparably many switch assets with near-chance direction accuracy and therefore lead on signed switch recall without demonstrating switch-specific direction skill. MB-LightGCN's rise is close to Random on both components. At $K=50$, their switch signed recalls remain .0683, .0650, and .0437, respectively, below Random's .0734; the result is therefore not specific to the ten-position cutoff.

\subsection{Holding asset retrieval fixed}
Table~\ref{tab:direction} changes only direction assignment on one GBDT asset order, so every rule has asset P@10 of .7874. Entity majority uses training-period side frequencies, last side repeats the latest recorded action, and gap-conditioned counts condition training transitions on prior side and elapsed time. The learned rule uses signed historical amounts, gaps, frequencies, and interactions.

\begin{table}[t]
\caption{Direction rules on one fixed asset order. $\BAtrans$ averages continuation- and switch-hit accuracy.}
\label{tab:direction}
\centering\small
\setlength{\tabcolsep}{3pt}
\begin{tabularx}{\linewidth}{@{}Yrrrr@{}}
\toprule
Rule & \shortstack{All-hit\\accuracy} & \shortstack{Continuation-hit\\accuracy} & \shortstack{Switch-hit\\accuracy} & $\BAtrans$\\
\midrule
Entity majority & .4956 & .4936 & .5015 & .4976\\
Last side & .7479 & 1.0000 & .0000 & .5000\\
Gap-conditioned count & .7463 & .9966 & .0036 & .5001\\
Learned signed history & .7592 & .9459 & .2052 & .5756\\
\bottomrule
\end{tabularx}
\end{table}

Last side attains high aggregate accuracy while failing every retrieved switch by construction. The learned head trades 5.41 percentage points of continuation-hit accuracy for 20.52 points on switch hits and is the only rule clearly above .5 in transition-balanced accuracy. Using unrounded per-query values, its paired query-bootstrap gains over last side are .0112 in all-hit accuracy (95\% CI [.0036, .0191]) and .2052 in switch-hit accuracy ([.1827, .2292]). It does not beat every rule on switch hits; instead, it gives the best balance across transition types.

\section{Discussion}
The results do not imply that switches are intrinsically harder or more valuable. Rather, aggregate evaluation answers a different question: it combines a continuation-heavy selected population with direction assignment. A strong aggregate ranker can therefore be useful while providing little evidence about change-sensitive capability. Reporting switch signed recall alone is also insufficient, because a low value can arise from missing switch assets or assigning their side incorrectly. Equation~\ref{eq:decomposition} separates these failure modes.

We recommend reporting all-target, continuation, and switch signed recall, switch-asset recall, and conditional direction accuracy, together with target density, switch prevalence, and the output-length recall ceiling. This protocol changes no optimization objective and does not privilege switches; it states which behavior an aggregate score covers. It also applies when a recurring item carries another typed or reversible action, such as cart addition/removal, like/dislike, or playlist addition/skip.

Our evidence remains bounded. Branch disclosures aggregate orders routed through an office rather than individual investor positions, and only the fifteen largest buying and selling branches are observed per asset-day. Absence is therefore not verified inactivity, nor is a recorded switch necessarily a personal position reversal. Results cover one market, horizon, and observation unit, and behavioral prediction does not establish investment utility.

\section{Conclusion}
Repeated assets frequently carry changed actions: 44.85\% of prior-known targets switch side in the primary cohort, and 40.03--46.61\% do so across alternative target definitions. Evaluating ten systems with the same signed-recall metric yields substantially different all-target and switch-target orderings. Several aggregate leaders retrieve switch assets but assign their directions poorly, a failure hidden by their continuation performance. Transition-specific reporting therefore complements, rather than replaces, aggregate evaluation. Future work should test the protocol across domains and horizons and develop objectives that jointly model item retrieval and action change.

\label{main-text-end}
\clearpage
\bibliographystyle{splncs04}
\bibliography{references}
\end{document}